\documentclass[11pt]{article}
\usepackage[T1]{fontenc}
\usepackage[utf8]{inputenc}
\usepackage{lmodern,microtype}
\usepackage[a4paper,margin=30mm]{geometry}
\usepackage{amsmath,amssymb,amsthm,mathtools}
\usepackage{booktabs,array,enumitem,float,longtable,tabularx}
\usepackage{needspace,xcolor,hyperref}
\usepackage{tikz}
\hypersetup{colorlinks=true,linkcolor=blue!55!black,citecolor=blue!55!black,urlcolor=blue!55!black,
 pdftitle={NP-Completeness of the Airplane Refueling Problem},
 pdfauthor={Tobias Harks}}
\newtheorem{theorem}{Theorem}[section]
\newtheorem{lemma}[theorem]{Lemma}
\newtheorem{proposition}[theorem]{Proposition}
\newtheorem{corollary}[theorem]{Corollary}
\theoremstyle{definition}

\theoremstyle{plain}

\newcolumntype{Y}{>{\raggedright\arraybackslash}X}
\newcolumntype{P}[1]{>{\raggedright\arraybackslash}p{#1}}

\title{NP-Completeness of the Airplane Refueling Problem}
\author{Tobias Harks\\[0.5ex]
{\small University of Passau}}
\date{\today}
\begin{document}
\maketitle
\begin{abstract}
We study the airplane refueling problem, in which $n$ aircraft start
with full tanks and may transfer fuel in flight, and the goal is to
choose a dropout order that maximizes the distance reached by the last
aircraft. The problem is equivalent to ordering jobs with processing
times $c_j$ and weights $v_j$ so as to maximize
$\sum_{j=1}^n v_j/C_j(\pi)$, where $C_j(\pi)$ is the completion time
of job $j$ in order $\pi$. Although a polynomial-time approximation
scheme is known, the exact complexity of the problem, posed as an
open question by Woeginger in 2010, remained unresolved. We close this gap,
showing that the decision version is NP-complete, even for positive
integer tank volumes and consumption rates. The reduction proceeds through a quadratic
ordering objective whose low-cost orders encode solutions of
\textsc{Partition}. We choose reciprocal weights so that this
quadratic objective appears in the cubic Taylor coefficient after
all completion times are shifted by a common constant. An exact
identity bounds the remaining terms uniformly over all orders, and
an auxiliary job implements the shift in the original problem.
The construction has polynomial binary encoding length. Using the
connections established by Gmeiner and Schulz, we also prove
NP-completeness for robust appointment scheduling with interval
uncertainty and a common underutilization rate, and for block
stacking without counterbalancing.
\end{abstract}
% ========================================================================
% Introduction
% ========================================================================
\section{Introduction}\label{sec:intro}
A fleet of $n$ aircraft, indexed by $J=\{1,\ldots,n\}$, takes off
together. Aircraft $j$ has a full tank of volume $v_j$ and consumes
fuel at rate $c_j$ per unit distance. While flying together, the
aircraft may transfer fuel instantaneously. Once an aircraft leaves
the fleet, it no longer contributes to consumption. The
\emph{airplane refueling problem} asks for a dropout order that
maximizes the distance reached by the last aircraft. Franklin~\cite{F1960}
already studied the range obtainable by such fuel transfers.

The problem has a compact scheduling formulation. Let $\pi$ list the
aircraft in the reverse of their dropout order, and let
$C_{\pi(i)}(\pi)=\sum_{k=1}^ic_{\pi(k)}$ be the total consumption rate of
the fleet just before aircraft $\pi(i)$ drops out. The best range for
this order is then $\sum_{j\in J}v_j/C_j(\pi)$
(see Proposition~\ref{ap:prop:range}). Reading aircraft as jobs with processing
times $c_j$ and weights $v_j$, the task is to order the jobs on a
single machine so as to maximize the weighted sum of reciprocal
completion times.

Woeginger~\cite{W2010} listed the complexity of airplane refueling as
an open problem in 2010. Since then, Gamzu and Segev~\cite{GaS2019}
obtained a polynomial-time approximation scheme (PTAS), and more
recently, Lomachenko and Enikeev~\cite{LE2026v2} showed that an
adaptive greedy rule is a $1/2$-approximation. However, the exact complexity of
the problem is still recorded as open, see also Gmeiner and Schulz~\cite{GS2026}. In this paper,
we close this gap by constructing a polynomial-time reduction from
\textsc{Partition}.

\Needspace{12\baselineskip}
\subsection{Our Results}\label{sec:our-results}
In the \emph{decision version} of airplane refueling, a rational
threshold $\theta$ is part of the input, and the question is whether
some order $\pi$ satisfies $\sum_{j\in J}v_j/C_j(\pi)\ge\theta$.
Our main result (Theorem~\ref{ap:thm:arp}) is the following.

\begin{quote}
\emph{The decision version of airplane refueling is NP-complete,
even when all tank volumes and consumption rates are positive integers.}
\end{quote}
This answers the complexity question posed by
Woeginger~\cite{W2010}. In particular, computing an optimal dropout
order is NP-hard.

Gmeiner and Schulz~\cite{GS2026} established connections between
airplane refueling, robust appointment scheduling, and block stacking
without counterbalancing. In
\hyperref[ap:prob:ras]{robust appointment scheduling}, one chooses an
order and allotted times for jobs whose durations lie in prescribed
intervals, minimizing the worst-case underutilization and overage
costs. In \hyperref[ap:prob:block]{block stacking without counterbalancing},
one orders blocks of different masses and widths to maximize the
stable overhang beyond a table edge, with no blocks serving as
counterweights. Section~\ref{ap:sec:models} gives formal decision
problems in the corresponding boxes and explains their objective
correspondences with airplane refueling.

Our reduction yields NP-completeness for both applications. It first
establishes NP-completeness of \textsc{Shifted Reciprocal Sum}, where
a common positive integer is added to every completion time
(Theorem~\ref{ap:thm:shift}). This intermediate problem yields hardness
for robust appointment scheduling, where the offset is the common
underutilization rate. Adding an auxiliary job then gives hardness
for airplane refueling and, through the objective-preserving
stacking correspondence, for block stacking without counterbalancing.
Table~\ref{tab:scheduling-overview} records the restrictions under
which the results hold.

\begin{table}[H]
\centering\small
\caption{NP-completeness results. In each problem, the decision threshold
is rational and part of the input; all numerical data are encoded in binary.}
\label{tab:scheduling-overview}
\renewcommand{\arraystretch}{1.2}
\begin{tabularx}{\textwidth}{P{.32\textwidth}Y P{.14\textwidth}}
\toprule
Problem & Restriction & Reference\\\midrule
Airplane refueling; reciprocal completion-time maximization
 & Positive integer tank volumes and consumption rates
 & Thm.~\ref{ap:thm:arp}\\
Shifted reciprocal sum
 & Positive integer processing times and offset; positive rational weights
 & Thm.~\ref{ap:thm:shift}\\
Robust appointments with interval uncertainty
 & Common underutilization rate; all rates and interval endpoints positive integers
 & Cor.~\ref{ap:cor:ras}\\
Block stacking without counterbalancing
 & Positive integer masses and half-widths
 & Cor.~\ref{ap:cor:block}\\
\bottomrule
\end{tabularx}
\end{table}

Each reduction is computable in polynomial time. The constructed
numbers have polynomial binary encoding length, although their
magnitudes can be exponential in the input length. A proposed order
can be checked by exact rational arithmetic.

\subsection{Technical Overview}\label{sec:overview}
The key challenge of the hardness proof is to make the value of a
reciprocal sum encode a discrete partition condition. To this end, we
first express this condition by a quadratic ordering cost. We then choose weights that recover this
cost in the reciprocal objective and realize the required shift by
an auxiliary job.

\paragraph{A quadratic gadget.}
From a \textsc{Partition} instance with integers $e_1,\ldots,e_n$
satisfying $\sum_{i=1}^ne_i=2B$, we build $n$ item jobs of lengths
$e_i$ and one long separator job. Let $W$ be the sum of all job lengths,
including the separator. The cost $R(\pi)$ of an order $\pi$ is the
sum of squared distances of job midpoints from $W/2$, weighted by the
squared job lengths.
Centering the separator requires item jobs of total length $B$
before it. We choose its length so that any displacement costs more
than the item jobs can save. Lemma~\ref{core:lem:gap} then separates
the costs of \emph{balanced} orders, which center the separator, from
those of all other orders by an explicit additive gap.

\paragraph{Hiding the gadget in a Taylor coefficient.}
Consider the reciprocal objective with all completion times shifted by
a large integer offset $Z$, that is, $F(\pi)=\sum_{j\in J}b_j/(Z+C_j(\pi))$.
We choose the weights $b_j$ so that the Taylor expansion in powers
of $Z^{-1}$ first distinguishes orders through the quadratic cost
$R(\pi)$. More precisely, the coefficients of $Z^0$, $Z^{-1}$, and
$Z^{-2}$ are independent of the order, while the coefficient of
$Z^{-3}$ equals a constant minus $R(\pi)/2$. Lemma~\ref{ap:lem:identity} states this as an exact
identity with a remainder of order $Z^{-4}$ that is bounded uniformly
over all orders. Thus, for $Z$ large enough, the gap of the
gadget dominates the remainder. This proves NP-completeness of the associated
decision problem, \textsc{Shifted Reciprocal Sum}
(Theorem~\ref{ap:thm:shift}).

\paragraph{Removing the offset.}
Scaling makes the weights integral. An auxiliary job of length $Z$,
whose weight is so large that every optimal order processes it first,
then plays the role of the offset in the unshifted problem
(Lemma~\ref{ap:lem:dummy}).
\subsection{Related Work}\label{ap:sec:related-work}
\paragraph{Airplane refueling and reciprocal scheduling.}
Gamzu and Segev~\cite{GaS2019} give a PTAS and a simpler
$1/12$-approximation algorithm. Lomachenko and
Enikeev~\cite[Theorem~1 and Section~3]{LE2026v2} analyze the adaptive
rule that, after total processing time $t$, chooses a remaining job
maximizing $v_j/[c_j(t+c_j)]$. Their revised analysis gives a
$1/2$-approximation for every resolution of ties, with an
$O(n\log n)$ implementation and $O(n)$ space in the real-RAM model.
The proof bounds the loss of moving the greedy choice to the front
using a block exchange in an optimal order.

Exact approaches exploit precedence and mathematical programming.
V\'asquez~\cite{V2015} establishes interval precedence properties and
pruning rules. Li et al.~\cite{LHLC2019} develop a recursive
exact algorithm that branches on possible start times of a selected
job. Their running-time bound depends on the number of orders
satisfying the precedence rules.
The equivalent $N$-vehicle exploration formulation has also been
addressed through mixed-integer linear models by Wang et
al.~\cite{WSLC2015} and Zhang and Cui~\cite{ZC2021}.

\paragraph{Nonlinear scheduling costs.}
For the increasing concave function $f(C)=-1/C$, airplane refueling
is equivalent to minimizing $\sum_{j\in J}v_j f(C_j(\pi))$.
This places it in the scheduling family conventionally
written $1\,\|\,\sum w_j f(C_j)$.
For the linear cost $f(C)=C$, Smith's rule~\cite{Smith1956} orders
jobs by nondecreasing processing-time-to-weight ratio.
H\"ohn and Jacobs~\cite{HJ2015} analyze Smith's rule for nonlinear costs,
while Megow and Verschae~\cite{MV2018} obtain a PTAS for nonnegative
nondecreasing global cost functions through varying-speed scheduling.
Power costs take the form $f(C)=C^\beta$; airplane refueling corresponds
to $\beta=-1$ with maximization as the objective direction.
For $\beta>0$, Bansal et al.~\cite{BDTV2017}
study local and global precedence and list the exact complexity of
minimizing $\sum_{j\in J}w_jC_j(\pi)^\beta$ for fixed $\beta\ne1$
as open.

\paragraph{Location-dependent knapsack.}
Da Silva, Pedrosa, and Schouery~\cite{SPS2026} study knapsack packing
where an item $j$ contributes $v_jp_j(h)$ at location $h$, the total
weight of preceding items. They prove strong NP-hardness for
nonincreasing piecewise-linear profit functions with two pieces,
using a reduction from total weighted tardiness. Our reciprocal
objective is a special case of their formulation. For an integer-data
refueling instance, take item weights $c_j$, capacity $W=\sum_{j\in J}c_j$, and
\[
 p_j(h)=\frac{1}{h+c_j}.
\]
All items fit in the knapsack. Appending an omitted item preserves
the contributions of the preceding items and adds a positive
contribution. Hence, every optimum includes all items and has value
$\mathcal A(\pi)$ for its order $\pi$. Thus, Theorem~\ref{ap:thm:arp}
implies NP-hardness of their problem already for the reciprocal profit
functions above. This complements the strong NP-hardness result of
da Silva, Pedrosa, and Schouery~\cite[Section~4.2]{SPS2026}, whose
construction uses piecewise-linear profits.

\paragraph{Robust appointment scheduling.}
Mittal, Schulz, and Stiller~\cite{MSS2014} introduced the interval-uncertainty
model used here. One chooses the order and allotted times of appointments
whose durations vary within prescribed intervals, minimizing the
worst-case total cost. Early completion incurs underutilization costs,
whereas overruns incur overage costs and can delay later appointments.
When the appointment order is fixed and the per-unit
underutilization cost is common to all jobs, optimal time allocations
have a closed form. Choosing the order is a separate optimization problem.
The connection to nonlinear single-machine scheduling yields an efficient
PTAS (EPTAS), using Stiller and Wiese~\cite{SW2010}; Schulz and
Udwani~\cite{SU2019} also give a simple $1.0604$-approximation for this
homogeneous-cost ordering problem. They also prove strong NP-hardness
when underutilization costs are heterogeneous, already with two
distinct values. For the restriction to a common underutilization
rate, Section~\ref{sec:applications} proves NP-completeness.

Kong et al.~\cite{KLTZ2013}, Mak, Rong, and Zhang~\cite{MRZ2015},
and Zhang, Shen, and Erdogan~\cite{ZSE2017} study robust models with
distributional ambiguity and moment or support information.
Bauerhenne, Kolisch, and Schulz~\cite{BKS2026} combine interval service
times and no-shows with individual waiting-time guarantees. These
assumptions lead to different scheduling problems from the
interval-uncertainty cost model considered here.

\paragraph{Block stacking and equivalences.}
For blocks with given masses and widths, the block-stacking problem
asks for an order and horizontal placement, with one block per layer,
that maximize the overhang beyond a table edge while maintaining equilibrium.
Following Gmeiner and Schulz~\cite{GS2026}, we consider the fully
right-aligned variant: the center of mass of each upper substack lies
at the right edge of its support, so no blocks serve as counterweights.
For identical blocks, Hall~\cite{Hall2005} discusses the classical
harmonic stacks. Unrestricted arrangements with counterbalancing
achieve overhang of order $n^{1/3}$; see Paterson and
Zwick~\cite{PZ2009} and Paterson et al.~\cite{PPTWZ2009}.

Gmeiner and Schulz~\cite{GS2026} prove NP-hardness of block stacking with
counterbalancing. For the restriction to fully right-aligned stacks,
they establish an objective-preserving equivalence with airplane refueling
(Theorem~9), obtaining a PTAS (Corollary~10). They also show that exact
polynomial-time solvability of homogeneous-cost robust appointment
scheduling is equivalent to that of airplane refueling (Theorem~15).
Their paper explicitly leaves the exact complexity of these three
restricted variants open. We use these correspondences to transfer
the rational decision thresholds of the reduction to the two
application problems.

\paragraph{Organization.}
Section~\ref{ap:sec:models} states the problems and their common
ordering objective. Section~\ref{ap:sec:npcomplete} proves
NP-completeness through the quadratic gadget, the reciprocal embedding,
and removal of the offset. Section~\ref{sec:applications} gives the
hardness consequences for robust appointment scheduling and block
stacking.

% ========================================================================
% Problems
% ========================================================================
\section{Problems and the Common Ordering Objective}\label{ap:sec:models}
We state the refueling problem and its two applications using the
reciprocal ordering objectives underlying the connections of Gmeiner
and Schulz~\cite{GS2026}. The refueling and stacking objectives agree,
while the appointment cost is an affine function of a shifted sum.
We describe these correspondences before using them to transfer
decision thresholds. All numerical input is rational and encoded in binary.

\paragraph{Single-machine reciprocal scheduling.}
Jobs $j\in J$ have processing times $c_j>0$ and weights $v_j>0$.
We also call $c_j$ the length of job $j$.
They are processed without preemption on one machine, starting at zero.
An order $\pi$ is a permutation of $J$, with $\pi(i)$ denoting the
job in position $i$. The objective is to maximize
\begin{equation}\label{ap:eq:arp}
 \mathcal A(\pi)=\sum_{j\in J}\frac{v_j}{C_j(\pi)},\qquad
 C_{\pi(i)}(\pi)=\sum_{k=1}^ic_{\pi(k)}.
\end{equation}
Idle time cannot improve this objective, since every summand decreases
with its completion time.

\paragraph{Airplane refueling.}
Aircraft start together with full tanks of volume $v_j$ and consume fuel
at rate $c_j$ per unit distance. They may transfer fuel instantaneously
in flight; a departing aircraft no longer contributes to consumption.
The goal is to choose a dropout order that maximizes the range of
the last aircraft.
To relate this problem to scheduling, let $\pi$ denote the reverse
of the dropout order. During the stage ending with the departure of
aircraft $\pi(i)$, the aircraft still flying are
$\pi(1),\ldots,\pi(i)$. Their total consumption rate is
$C_{\pi(i)}(\pi)$, the completion time of job $\pi(i)$ in the
scheduling formulation. The following standard identity shows that
the best range for this dropout order is exactly $\mathcal A(\pi)$;
see Franklin~\cite{F1960} and Gmeiner and Schulz~\cite{GS2026}.

\begin{proposition}[Range for a fixed dropout order]\label{ap:prop:range}
Fix a dropout order $\omega(1),\ldots,\omega(n)$, where $n=|J|$.
Stage $i$ is the flight interval ending with the departure of aircraft
$\omega(i)$, during which the total fuel consumption rate is
$\Gamma_i:=\sum_{k=i}^n c_{\omega(k)}$.
The maximum range for this order is
\[
 \sum_{i=1}^n\frac{v_{\omega(i)}}{\Gamma_i}.
\]
For the reverse order $\pi(i)=\omega(n+1-i)$, this is
$\mathcal A(\pi)$ from~\eqref{ap:eq:arp}.
\end{proposition}
\begin{proof}
We first give a fuel-transfer policy that attains the stated range
and then bound the range of any policy with the same dropout order.
During stage $i$, aircraft $\omega(i)$ supplies its own consumption
and replenishes the fuel consumed by all continuing aircraft, whose
tanks remain full. The tank of aircraft $\omega(i)$ empties after
distance $v_{\omega(i)}/\Gamma_i$, so the displayed range is feasible.

For the upper bound, let $q_i$ be the fuel consumed during stage $i$
and put $T_i:=\sum_{k=i+1}^nq_k$ for $i=0,\ldots,n$, so $T_n=0$.
Fuel consumed after the $i$-th departure is carried by the remaining
aircraft at that moment. Their tank capacities therefore imply
\[
 T_i\le\sum_{k=i+1}^nv_{\omega(k)},\qquad i=0,\ldots,n-1,
\]
where $i=0$ refers to the start of the flight.
Since $1/\Gamma_i$ increases with $i$, summation by parts gives
\[
 \sum_{i=1}^n\frac{q_i}{\Gamma_i}
 =\frac{T_0}{\Gamma_1}
  +\sum_{i=1}^{n-1}T_i
       \left(\frac1{\Gamma_{i+1}}-\frac1{\Gamma_i}\right)
 \le\sum_{i=1}^n\frac{v_{\omega(i)}}{\Gamma_i}.
\]
The left-hand side is the total distance flown, which proves the bound.
\end{proof}

\par\medskip
\begingroup
\setlength{\fboxsep}{8pt}
\noindent\fbox{%
\begin{minipage}{\dimexpr\linewidth-2\fboxsep-2\fboxrule\relax}
\textnormal{\textsc{Airplane Refueling}}\par\smallskip
\textbf{Input.} A nonempty finite fleet $J$, positive rational tank volumes $v_j$
and consumption rates $c_j$ for $j\in J$, and a rational threshold $\theta$.
All numerical data are encoded in binary.

\smallskip
\noindent\textbf{Question.} Does there exist a dropout order for which the
last aircraft can reach distance at least $\theta$?
Equivalently, by Proposition~\ref{ap:prop:range}, does there exist an
order $\pi$ of $J$ with
\[
 \mathcal A(\pi)=\sum_{j\in J}\frac{v_j}{C_j(\pi)}\ge\theta\,?
\]
\end{minipage}%
}\par
\endgroup
\medskip

\Needspace{20\baselineskip}
\paragraph{Shifted reciprocal sums.}
The reduction uses an intermediate problem with a common positive
integer offset $Z$ added to the completion times. This offset provides
a common value around which to expand the reciprocal terms and encode
the quadratic ordering cost. An initial job will later implement the
same delay in the ordinary refueling problem. We use $b_j$ for the
weights of the shifted problem to distinguish them from the tank
volumes in the final instance.

\par\medskip
\begingroup
\setlength{\fboxsep}{8pt}
\noindent\fbox{%
\begin{minipage}{\dimexpr\linewidth-2\fboxsep-2\fboxrule\relax}
\textnormal{\textsc{Shifted Reciprocal Sum}}\par\smallskip
\textbf{Input.} A nonempty finite job set $J$, a positive integer processing time $c_j$
and a positive rational weight $b_j$ for each $j\in J$, a positive
integer offset $Z$, and a rational threshold $\theta$.
All numerical data are encoded in binary.

\smallskip
\noindent\textbf{Question.} Does there exist an order $\pi$ of $J$ such that
\[
 \sum_{j\in J}\frac{b_j}{Z+C_j(\pi)}\ge\theta\,?
\]
The completion times $C_j(\pi)$ are defined in~\eqref{ap:eq:arp}.
\end{minipage}%
}\par
\endgroup
\medskip

\paragraph{Robust appointment scheduling.}
A nonempty finite set $J$ of jobs has durations that vary independently
in prescribed intervals $[\underline p_j,\overline p_j]$, where
$0<\underline p_j\le\overline p_j$. The goal is to choose their order
and allotted times in advance so as to minimize the worst-case cost.
Early completion incurs common underutilization rate $u>0$; overruns
incur job-specific rate $o_j>0$ and delay later jobs.
Write $\Delta_j=\overline p_j-\underline p_j$. An appointment order is a
bijection $\rho:J\to\{1,\ldots,|J|\}$, where $\rho(j)$ is the position
of job $j$. Mittal, Schulz, and Stiller~\cite{MSS2014}
show that, for a fixed order, optimizing the allotted times gives the cost
\begin{equation}\label{ap:eq:robustcost}
 \mathcal B(\rho)=\sum_{j\in J}\Delta_j\frac{uO_j(\rho)}{u+O_j(\rho)},\qquad
 O_j(\rho)=\sum_{\substack{k\in J\\ \rho(k)\ge\rho(j)}}o_k.
\end{equation}
The suffix sum $O_j(\rho)$ includes the overage rate $o_j$ of job $j$ and
the overage rates of all later appointments. The optimal allotted time of job $j$
is $\underline p_j+\Delta_jO_j(\rho)/(u+O_j(\rho))$, which yields the displayed cost.
Thus, after optimizing the time allocations, the decision problem
can be stated in terms of the appointment order alone.

\par\medskip
\begingroup
\setlength{\fboxsep}{8pt}
\noindent\phantomsection\label{ap:prob:ras}\fbox{%
\begin{minipage}{\dimexpr\linewidth-2\fboxsep-2\fboxrule\relax}
\textnormal{\textsc{Robust Appointment Scheduling}}\par\smallskip
\textbf{Input.} A nonempty finite job set $J$, positive rational
interval endpoints $\underline p_j\le\overline p_j$ and overage rates
$o_j$ for $j\in J$, a common positive rational underutilization rate
$u$, and a rational threshold $\Theta$. All numerical data are encoded
in binary.

\smallskip
\noindent\textbf{Question.} Is there an appointment order and an
allocation of time slots whose worst-case total cost is at most
$\Theta$? Equivalently, is there a bijection
$\rho:J\to\{1,\ldots,|J|\}$ with
\[
 \mathcal B(\rho)\le\Theta,
\]
where $\mathcal B(\rho)$ is given by~\eqref{ap:eq:robustcost}?
\end{minipage}%
}\par
\endgroup
\medskip

To relate this problem to the shifted reciprocal objective, observe that
$uO_j(\rho)/(u+O_j(\rho))=u-u^2/(u+O_j(\rho))$. Thus, minimizing $\mathcal B$ amounts to
maximizing $\sum_{j\in J}\Delta_j/(u+O_j(\rho))$. After reversal of the order, this
is the reciprocal objective with processing times $o_j$, weights $\Delta_j$, and
offset $u$.

\paragraph{Block stacking without counterbalancing.}
A nonempty finite set $J$ consists of blocks with positive masses
$\mu_j$ and half-widths $\ell_j$. Each block has uniform density.
We arrange the blocks one per layer to maximize the stable overhang
beyond a table edge. We require \emph{full right alignment}: the center
of mass of every upper substack lies at the right edge of the block
immediately below it, and the center of mass of the whole stack lies
at the table edge. Thus, every block contributes to the overhang and
none serves as a counterweight. The overhang of the top-to-bottom
order $\pi$ is
\begin{equation}\label{ap:eq:block}
 \sum_{j\in J}\frac{\ell_j\mu_j}{\mathsf M_j(\pi)},\qquad
 \mathsf M_{\pi(i)}(\pi)=\sum_{k=1}^i\mu_{\pi(k)}.
\end{equation}
Here $\mathsf M_j(\pi)$ is the total mass of block $j$ and all blocks
above it in the order $\pi$. Full right alignment fixes the overhang
for each order, so the corresponding decision problem is as follows.

\par\medskip
\begingroup
\setlength{\fboxsep}{8pt}
\noindent\phantomsection\label{ap:prob:block}\fbox{%
\begin{minipage}{\dimexpr\linewidth-2\fboxsep-2\fboxrule\relax}
\textnormal{\textsc{Block Stacking without Counterbalancing}}\par\smallskip
\textbf{Input.} A nonempty finite block set $J$, positive rational
masses $\mu_j$ and half-widths $\ell_j$ for $j\in J$, and a rational
threshold $\Theta$. All numerical data are encoded in binary.

\smallskip
\noindent\textbf{Question.} Does there exist a fully right-aligned
stacking order $\pi$ whose overhang is at least $\Theta$, that is,
\[
 \sum_{j\in J}\frac{\ell_j\mu_j}{\mathsf M_j(\pi)}\ge\Theta,
\]
where $\mathsf M_j(\pi)$ is defined in~\eqref{ap:eq:block}?
\end{minipage}%
}\par
\endgroup
\medskip

The overhang is the reciprocal objective $\mathcal A(\pi)$ with
processing times $\mu_j$ and weights
$\ell_j\mu_j$, an exact equivalence stated in Theorem~9 of
Gmeiner and Schulz~\cite{GS2026}.

For more details on these application variants and their
equivalences, we refer the reader to Sections~4--6 of Gmeiner and
Schulz~\cite{GS2026}.
We establish scheduling hardness by embedding the quadratic gadget of
Subsection~\ref{sec:core} directly into the reciprocal objective.

% ========================================================================
% The gadget
% ========================================================================
\Needspace{12\baselineskip}
\section{NP-Completeness}\label{ap:sec:npcomplete}
We reduce \textsc{Partition} to \textsc{Airplane Refueling} in three
steps. The first step constructs a quadratic ordering cost with a
uniform gap between yes- and no-instances. The second step chooses
reciprocal weights and a common offset so that this gap determines
which orders exceed a rational threshold. The third step replaces
the offset by an auxiliary job. Each step preserves polynomial binary
encoding length.

\subsection{A Quadratic Partition Gadget}\label{sec:core}
An instance of \textsc{Partition} consists of positive integers, and
the question is whether some of them sum to exactly half of the total.
Let $e_1,\ldots,e_n$ be positive integers with
$\sum_{i=1}^n e_i=2B$. Karp~\cite{Karp1972} showed that
\textsc{Partition} is NP-complete. The even-total restriction remains
NP-complete, because doubling all input integers reduces arbitrary
\textsc{Partition} to it.
In this reduction, $n$ counts the \textsc{Partition} integers, so the
gadget has $n+1$ jobs and the final refueling instance has $n+2$ aircraft.
We create $n$ item jobs with lengths $c_i=e_i$ and a separator job of
length $c_0=L$, where $L$ will be fixed below. The job set is
$J=\{0,1,\ldots,n\}$. Placing the separator at the center of the
schedule requires items of total length $B$ on either side. We will
penalize displacement from this position by a quadratic cost.
The separator must be long enough that moving it by one unit costs
more than any possible saving on the items. For this purpose, we choose
\begin{equation}\label{core:eq:gadget}
 \sigma=\sum_{i=1}^n e_i^2,\qquad L=2B\sigma+1,\qquad W=L+2B.
\end{equation}
Here $W=\sum_{j\in J}c_j$ is the total job length.
Lemma~\ref{core:lem:gap} below establishes the resulting cost gap.

For each job $j$, the start time that would place its midpoint at
the common center $W/2$ is $(W-c_j)/2$. We therefore assign the target
\begin{equation}\label{core:eq:targets}
 t_j=\frac{W-c_j}{2}.
\end{equation}
In particular, $t_0=B$ and $t_i=B+L/2-e_i/2$.
For an order $\pi$ of the jobs, let $s_j(\pi)$ be the total
length of the jobs preceding job $j$ in $\pi$. This is the
start time of job $j$ when the schedule starts at zero and has no idle
time. We weight each squared deviation by the square of the job's
length. This assigns the largest weight to the separator. Along
with the cost, we define the constant $K$, which will serve as an
upper bound on the cost of orders in which the separator is centered:
\begin{equation}\label{core:eq:R}
 R(\pi)=\sum_{j\in J} c_j^2\bigl(s_j(\pi)-t_j\bigr)^2,\qquad
 K=\sigma(L/2+B)^2.
\end{equation}
Thus, $R(\pi)$ measures the weighted squared deviation of job
midpoints from $W/2$, since
$s_j(\pi)-t_j=s_j(\pi)+c_j/2-W/2$.
The lengths $c_j$, targets $t_j$, and bound $K$ depend only
on the instance; $s_j(\pi)$ and $R(\pi)$ depend on the order.
Since $L/2+B=W/2$, we can also write $K=\sigma W^2/4$.

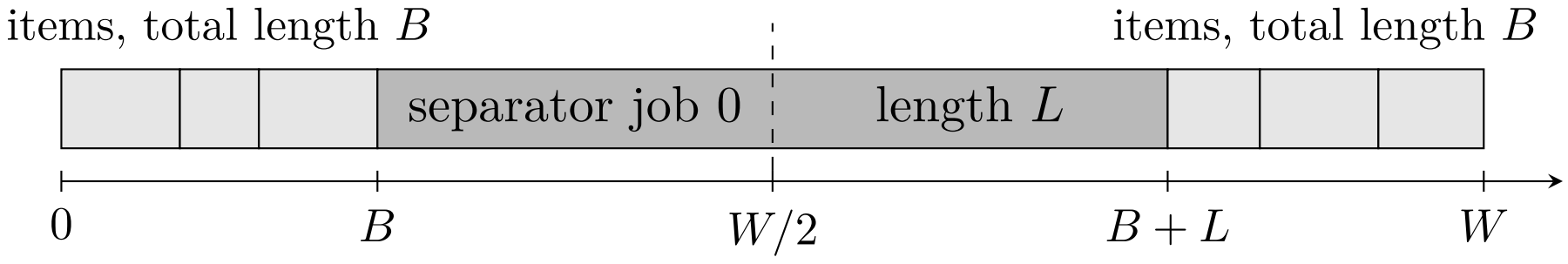
\begin{figure}[H]
\centering
\begin{tikzpicture}[x=1cm,y=1cm,>=stealth]
 \draw[fill=gray!20] (0,0) rectangle (0.9,0.6);
 \draw[fill=gray!20] (0.9,0) rectangle (1.5,0.6);
 \draw[fill=gray!20] (1.5,0) rectangle (2.4,0.6);
 \draw[fill=gray!55] (2.4,0) rectangle (8.4,0.6);
 \node at (3.9,0.3) {separator job $0$};
 \node at (6.9,0.3) {length $L$};
 \draw[fill=gray!20] (8.4,0) rectangle (9.1,0.6);
 \draw[fill=gray!20] (9.1,0) rectangle (10.0,0.6);
 \draw[fill=gray!20] (10.0,0) rectangle (10.8,0.6);
 \node[above] at (1.2,0.62) {\small items, total length $B$};
 \node[above] at (9.6,0.62) {\small items, total length $B$};
 \draw[->] (0,-0.25) -- (11.4,-0.25);
 \foreach \x/\lab in {0/{$0$},2.4/{$B$},5.4/{$W/2$},8.4/{$B+L$},10.8/{$W$}}
   {\draw (\x,-0.33) -- (\x,-0.17); \node[below] at (\x,-0.33) {\small\lab};}
 \draw[dashed] (5.4,-0.17) -- (5.4,0.95);
\end{tikzpicture}
\caption{A balanced order $\pi$ of the gadget. The separator
job starts at its target $t_0=B$ exactly when the item jobs before it
have total length $B$, that is, when they solve the \textsc{Partition}
instance. The cost $R(\pi)$ adds up the squared distances of the job
midpoints from $W/2$, weighted by the squared job lengths.}
\label{fig:gadget}
\end{figure}

We call an order $\pi$ \emph{balanced} if $s_0(\pi)=B$, that is, if
the item jobs before the separator have total length $B$;
otherwise it is \emph{unbalanced}.
Figure~\ref{fig:gadget} illustrates a balanced order.

We obtain the following gap between balanced and unbalanced orders.

\begin{lemma}[Uniform gap]\label{core:lem:gap}
Every balanced order $\pi$ has $R(\pi)\le K$, and every unbalanced
order $\pi$ has $R(\pi)\ge K+L$.
Thus the \textnormal{\textsc{Partition}} instance is a yes-instance exactly when
some order $\pi$ has $R(\pi)\le K$.
\end{lemma}
\begin{proof}
We compare the contributions of the separator and the item jobs in
the two cases. If $\pi$ is balanced, the separator contributes zero to $R(\pi)$.
Every item midpoint lies in $[0,W]$, so
$|s_i(\pi)-t_i|\le W/2=L/2+B$ for $i=1,\ldots,n$.
Hence, $R(\pi)\le\sigma(L/2+B)^2=K$.

If $\pi$ is unbalanced, integrality of the start times gives
$|s_0(\pi)-B|\ge1$, so the separator contributes at least $L^2$;
see Figure~\ref{fig:gadget-unbalanced}.
For an item before the separator, $s_i(\pi)\le2B-e_i$; for an item
after it, $s_i(\pi)\ge L$. Thus, the item midpoint lies in $[0,2B]$
or in $[L,W]$, respectively. Its distance from $W/2$ is at least
$L/2-B$, so $|s_i(\pi)-t_i|\ge L/2-B$ in either case. Since
$\sigma\ge1$, we have $L/2-B=B(\sigma-1)+1/2>0$. Squaring these
bounds therefore gives $R(\pi)\ge L^2+\sigma(L/2-B)^2$, and
\[
 L^2+\sigma(L/2-B)^2-K=L^2-2LB\sigma=L.
\]
Finally, the item jobs before the separator have total length $B$
exactly when they form a solution to \textsc{Partition}.
Thus, a balanced order exists if and only if the instance is a
yes-instance, as claimed.
\end{proof}
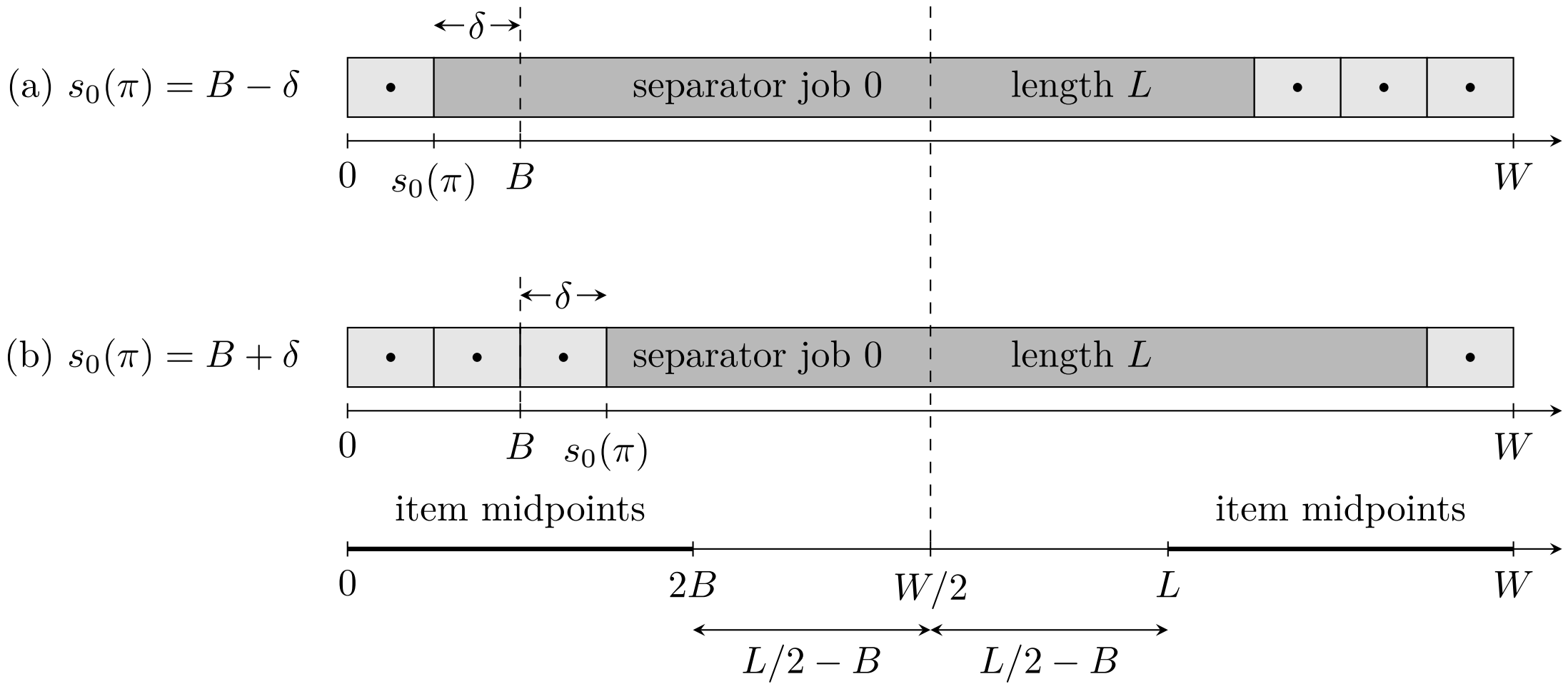
\begin{figure}[H]
\centering
\begin{tikzpicture}[x=1cm,y=1cm,>=stealth,font=\small]
 \begin{scope}[yshift=2.5cm]
  \node[anchor=east] at (-0.3,0.275) {(a) $s_0(\pi)=B-\delta$};
  \draw[fill=gray!20] (0,0) rectangle (0.8,0.55);
  \draw[fill=gray!55] (0.8,0) rectangle (8.4,0.55);
  \foreach \a/\b in {8.4/9.2,9.2/10.0,10.0/10.8}
   {\draw[fill=gray!20] (\a,0) rectangle (\b,0.55);}
  \node at (3.8,0.275) {separator job $0$};
  \node at (6.8,0.275) {length $L$};
  \foreach \x in {0.4,8.8,9.6,10.4}
   {\fill (\x,0.275) circle (1.2pt);}
  \draw[dashed] (1.6,-0.14) -- (1.6,1.02);
  \draw[<->] (0.8,0.85) -- node[fill=white,inner sep=1pt] {$\delta$} (1.6,0.85);
  \draw[->] (0,-0.22) -- (11.25,-0.22);
  \foreach \x/\lab in {0/{$0$},0.8/{$s_0(\pi)$},1.6/{$B$},10.8/{$W$}}
   {\draw (\x,-0.29) -- (\x,-0.15);
    \node[below] at (\x,-0.29) {\lab};}
 \end{scope}
 \begin{scope}
  \node[anchor=east] at (-0.3,0.275) {(b) $s_0(\pi)=B+\delta$};
  \foreach \a/\b in {0/0.8,0.8/1.6,1.6/2.4}
   {\draw[fill=gray!20] (\a,0) rectangle (\b,0.55);}
  \draw[fill=gray!55] (2.4,0) rectangle (10.0,0.55);
  \draw[fill=gray!20] (10.0,0) rectangle (10.8,0.55);
  \node at (3.8,0.275) {separator job $0$};
  \node at (6.8,0.275) {length $L$};
  \foreach \x in {0.4,1.2,2.0,10.4}
   {\fill (\x,0.275) circle (1.2pt);}
  \draw[dashed] (1.6,-0.14) -- (1.6,1.02);
  \draw[<->] (1.6,0.85) -- node[fill=white,inner sep=1pt] {$\delta$} (2.4,0.85);
  \draw[->] (0,-0.22) -- (11.25,-0.22);
  \foreach \x/\lab in {0/{$0$},1.6/{$B$},2.4/{$s_0(\pi)$},10.8/{$W$}}
   {\draw (\x,-0.29) -- (\x,-0.15);
    \node[below] at (\x,-0.29) {\lab};}
 \end{scope}
 \draw[dashed] (5.4,-1.43) -- (5.4,3.55);
 \draw[->] (0,-1.5) -- (11.25,-1.5);
 \draw[line width=1.2pt] (0,-1.5) -- (3.2,-1.5);
 \draw[line width=1.2pt] (7.6,-1.5) -- (10.8,-1.5);
 \node[above] at (1.6,-1.44) {item midpoints};
 \node[above] at (9.2,-1.44) {item midpoints};
 \foreach \x/\lab in {0/{$0$},3.2/{$2B$},5.4/{$W/2$},7.6/{$L$},10.8/{$W$}}
  {\draw (\x,-1.57) -- (\x,-1.43);
   \node[below] at (\x,-1.57) {\lab};}
 \draw[<->] (3.2,-2.25) -- node[below] {$L/2-B$} (5.4,-2.25);
 \draw[<->] (5.4,-2.25) -- node[below] {$L/2-B$} (7.6,-2.25);
\end{tikzpicture}
\caption{Unbalanced orders with $\delta=|s_0(\pi)-B|\ge1$.
The separator contributes $L^2\delta^2\ge L^2$ to $R(\pi)$.
Black dots mark item midpoints, each of which lies in $[0,2B]$ or
$[L,W]$. The lower axis shows that their distance from $W/2$ is at
least $L/2-B$, giving $|s_i(\pi)-t_i|\ge L/2-B$.}
\label{fig:gadget-unbalanced}
\end{figure}

% ========================================================================
% Embedding
% ========================================================================
\subsection{Embedding the Gap into a Reciprocal Sum}\label{ap:sec:embedding}
We now transfer the quadratic gap to \textsc{Shifted Reciprocal Sum}.
The idea is to choose weights so that the first order-dependent
Taylor coefficient of the reciprocal objective equals a constant
minus $R(\pi)/2$. To identify which terms are independent of the
order, we first establish three sum identities. The first two remove
lower-order terms from the comparison of orders; the third isolates
the quadratic term that will encode the gadget. These identities
hold for any finite job set.

For a finite job set $J$ with processing times $c_j>0$ and
$\sum_{j\in J}c_j=W$, define
\begin{equation}\label{ap:eq:moments}
 I_1=\frac{W^2-\sum_{j\in J}c_j^2}{2},\qquad
 I_2=\frac{W^3-\sum_{j\in J}c_j^3}{3},\qquad
 I_3=\frac{W^4-\sum_{j\in J}c_j^4}{4}.
\end{equation}
These numbers do not depend on the order. They appear in the
following identities, which hold for every order.

\begin{lemma}[Sum identities]\label{ap:lem:moments}
Let $c_j>0$ for $j\in J$, with $\sum_{j\in J}c_j=W$.
For any order $\pi$, put $z_j(\pi)=s_j(\pi)+c_j$. Then
\begin{align*}
 \sum_{j\in J}c_js_j(\pi)&=I_1,\quad
 \sum_{j\in J}c_js_j(\pi)z_j(\pi)=I_2,\\
 \sum_{j\in J}c_js_j(\pi)z_j(\pi)^2
 &=I_3+\frac12\sum_{j\in J}c_j^2s_j(\pi)^2.
\end{align*}
\end{lemma}
\begin{proof}
The first sum counts each unordered pair of distinct jobs once:
\[
 \sum_{j\in J}c_js_j(\pi)
 =\sum_{j\in J}\sum_{\substack{k\in J\\ s_k(\pi)<s_j(\pi)}}c_jc_k
 =\frac12\sum_{j\in J}\sum_{\substack{k\in J\\ k\ne j}}c_jc_k
 =\frac{W^2-\sum_{j\in J}c_j^2}{2}=I_1.
\]
For the other identities, the job intervals partition $[0,W]$. Thus
\begin{align*}
 \frac{W^3}{3}
 &=\int_0^W\xi^2\,\mathrm d\xi
   =\sum_{j\in J}\int_{s_j(\pi)}^{s_j(\pi)+c_j}\xi^2\,\mathrm d\xi\\
 &=\sum_{j\in J}\frac{(s_j(\pi)+c_j)^3-s_j(\pi)^3}{3}
   =\sum_{j\in J}\left(c_js_j(\pi)^2+c_j^2s_j(\pi)+\frac{c_j^3}{3}\right).
\end{align*}
Subtracting $\frac13\sum_{j\in J}c_j^3$ gives the second identity,
since $c_js_j(\pi)^2+c_j^2s_j(\pi)=c_js_j(\pi)z_j(\pi)$.
Similarly,
\begin{align*}
 \frac{W^4}{4}
 &=\int_0^W\xi^3\,\mathrm d\xi
   =\sum_{j\in J}\int_{s_j(\pi)}^{s_j(\pi)+c_j}\xi^3\,\mathrm d\xi\\
 &=\sum_{j\in J}\frac{(s_j(\pi)+c_j)^4-s_j(\pi)^4}{4}
   =\sum_{j\in J}\left(c_js_j(\pi)^3+\frac32c_j^2s_j(\pi)^2
                    +c_j^3s_j(\pi)+\frac{c_j^4}{4}\right).
\end{align*}
Subtracting $\frac14\sum_{j\in J}c_j^4$ and adding
$\frac12\sum_{j\in J}c_j^2s_j(\pi)^2$ yields the third identity,
because $c_js_j(\pi)z_j(\pi)^2
=c_js_j(\pi)^3+2c_j^2s_j(\pi)^2+c_j^3s_j(\pi)$.
\end{proof}

\paragraph{The reciprocal construction.}
Return to the jobs of Subsection~\ref{sec:core}, with processing
times $c_j$, targets $t_j$, total processing time $W$, constants $K$
and $L$, and cost $R(\pi)$ from~\eqref{core:eq:R}. We choose the offset
large enough that the contribution of the quadratic gap exceeds the
remainder in the reciprocal expansion. The following choice suffices:
\begin{equation}\label{ap:eq:Z}
 Z=16W^5+1.
\end{equation}
For the weights, the term $c_j(Z+c_j)$ makes the coefficients
through order $Z^{-2}$ independent of the job order. A correction
involving the target $t_j$ then supplies the terms needed to recover
the squared deviation in $R(\pi)$ at order $Z^{-3}$. Accordingly, define
\begin{equation}\label{ap:eq:weights}
 b_j=c_j(Z+c_j)-\frac{c_j^2t_j}{Z}.
\end{equation}
Since $0\le t_j\le W<Z$, one has $b_j>c_jZ>0$.
Consider the shifted reciprocal objective
\begin{equation}\label{ap:eq:shifted}
 F(\pi)=\sum_{j\in J}\frac{b_j}{Z+s_j(\pi)+c_j}.
\end{equation}

To see how these weights encode the quadratic cost, set $x=1/Z$
and rewrite the objective as the value of the rational function
\[
 \Phi_\pi(x)=\sum_{j\in J}
 \frac{c_j+c_j^2x-c_j^2t_jx^2}{1+(s_j(\pi)+c_j)x},
 \qquad F(\pi)=\Phi_\pi(1/Z).
\]
For each fixed order $\pi$, we use the Taylor expansion of $\Phi_\pi(x)$
about $x=0$ with the remainder in Peano form, $o(|x|^3)$ as $x\to0$.
It is obtained by expanding each reciprocal factor using
$(1+zx)^{-1}=1-zx+z^2x^2-z^3x^3+o(|x|^3)$, with $z=s_j(\pi)+c_j$,
and multiplying by the numerator. Summing over jobs and using
Lemma~\ref{ap:lem:moments} gives
\[
 \Phi_\pi(x)=W-I_1x
 +\left(I_2-\sum_{j\in J}c_j^2t_j\right)x^2
 +\left(\gamma-\frac12R(\pi)\right)x^3+o(|x|^3),
\]
where $I_1,I_2,I_3$ are given by~\eqref{ap:eq:moments} and
\[
 \gamma=-I_3+\sum_{j\in J}c_j^3t_j+\frac12\sum_{j\in J}c_j^2t_j^2.
\]
The coefficients through degree two agree for all orders. At degree
three, maximizing $\gamma-R(\pi)/2$ amounts to minimizing $R(\pi)$.
For the reduction, however, we evaluate at the specific value $x=1/Z$.
We therefore need a remainder bound that is uniform over all orders
and small enough to preserve the quadratic gap. The next lemma gives
an exact identity and such a bound.

\begin{lemma}[Exact identity with uniform remainder]\label{ap:lem:identity}
For a finite job set $J$, arbitrary positive processing times $c_j$ with $\sum_{j\in J}c_j=W$,
and targets $0\le t_j\le W$, let $Z>W$. For these jobs and targets,
define $R(\pi)=\sum_{j\in J}c_j^2(s_j(\pi)-t_j)^2$, the weights
by~\eqref{ap:eq:weights}, and $F(\pi)$ by~\eqref{ap:eq:shifted}. Then
\begin{equation}\label{ap:eq:expansion}
 F(\pi)=\mathcal E_{\mathrm{rec}}-\frac{R(\pi)}{2Z^3}+\varepsilon(\pi),\qquad
 |\varepsilon(\pi)|\le\frac{2W^5}{Z^4},
\end{equation}
where the constant
\begin{equation}\label{ap:eq:E}
 \mathcal E_{\mathrm{rec}}=W-\frac{I_1}{Z}
 +\frac{I_2-\sum_{j\in J}c_j^2t_j}{Z^2}
 +\frac{-I_3+\sum_{j\in J}c_j^3t_j+\tfrac12\sum_{j\in J}c_j^2t_j^2}{Z^3}
\end{equation}
is independent of the order.
\end{lemma}
\Needspace{8\baselineskip}
\begin{proof}
We first isolate the reciprocal terms and use finite algebraic
identities to separate their coefficients from the remainder. We
then apply Lemma~\ref{ap:lem:moments} to the coefficients and bound
the remainder uniformly over all orders.

Write $z_j(\pi)=s_j(\pi)+c_j$. Substituting the weights~\eqref{ap:eq:weights}
into~\eqref{ap:eq:shifted} and using $Z+c_j=Z+z_j(\pi)-s_j(\pi)$ gives
\begin{align*}
 F(\pi)
 &=\sum_{j\in J}\frac{c_j(Z+c_j)-c_j^2t_j/Z}{Z+z_j(\pi)}
  =\sum_{j\in J}\frac{c_j(Z+z_j(\pi))-c_js_j(\pi)-c_j^2t_j/Z}{Z+z_j(\pi)}\\
 &=W-\sum_{j\in J}\frac{c_js_j(\pi)}{Z+z_j(\pi)}
       -\frac1Z\sum_{j\in J}\frac{c_j^2t_j}{Z+z_j(\pi)}.
\end{align*}
We use the exact finite identities
\[
 \frac1{Z+z}=\frac1Z-\frac z{Z^2}+\frac{z^2}{Z^3}
                  -\frac{z^3}{Z^3(Z+z)},\qquad
 \frac1{Z+z}=\frac1Z-\frac z{Z^2}+\frac{z^2}{Z^2(Z+z)}.
\]
Applying the first identity to the sum with coefficient $c_js_j(\pi)$
and the second to the sum with coefficient $c_j^2t_j/Z$ yields
\begin{align*}
 F(\pi)
 &=W-\sum_{j\in J}c_js_j(\pi)\left(\frac1Z-\frac{z_j(\pi)}{Z^2}
                  +\frac{z_j(\pi)^2}{Z^3}-\frac{z_j(\pi)^3}{Z^3(Z+z_j(\pi))}\right)\\
 &\quad-\frac1Z\sum_{j\in J}c_j^2t_j\left(\frac1Z-\frac{z_j(\pi)}{Z^2}
                  +\frac{z_j(\pi)^2}{Z^2(Z+z_j(\pi))}\right).
\end{align*}
Grouping the terms by powers of $Z^{-1}$ gives
\begin{align*}
 F(\pi)
 &=W-\frac1Z\sum_{j\in J}c_js_j(\pi)
       +\frac1{Z^2}\left(\sum_{j\in J}c_js_j(\pi)z_j(\pi)-\sum_{j\in J}c_j^2t_j\right)\\
 &\quad+\frac1{Z^3}\left(-\sum_{j\in J}c_js_j(\pi)z_j(\pi)^2
                            +\sum_{j\in J}c_j^2t_jz_j(\pi)\right)
       +\varepsilon(\pi),
\end{align*}
where the remaining terms are exactly
\begin{equation}\label{ap:eq:remainder}
 \varepsilon(\pi)=
 \sum_{j\in J}\frac{c_js_j(\pi)z_j(\pi)^3-c_j^2t_jz_j(\pi)^2}{Z^3(Z+z_j(\pi))}.
\end{equation}

By Lemma~\ref{ap:lem:moments}, the coefficient of $Z^{-1}$ is $-I_1$
and that of $Z^{-2}$ is $I_2-\sum_{j\in J}c_j^2t_j$.
For the coefficient of $Z^{-3}$, we apply the third sum identity and
substitute $z_j(\pi)=s_j(\pi)+c_j$. Completing the square in
$s_j(\pi)-t_j$ then exposes the quadratic cost:
\begin{align*}
 -\sum_{j\in J}c_js_j(\pi)z_j(\pi)^2+\sum_{j\in J}c_j^2t_jz_j(\pi)
 &=-I_3-\frac12\sum_{j\in J}c_j^2s_j(\pi)^2
       +\sum_{j\in J}c_j^2t_js_j(\pi)+\sum_{j\in J}c_j^3t_j\\
 &=-I_3+\sum_{j\in J}c_j^3t_j+\frac12\sum_{j\in J}c_j^2t_j^2
       -\frac12\sum_{j\in J}c_j^2(s_j(\pi)-t_j)^2\\
 &=-I_3+\sum_{j\in J}c_j^3t_j+\frac12\sum_{j\in J}c_j^2t_j^2
       -\frac12R(\pi).
\end{align*}
Substituting the three coefficients into the grouped expression and
using~\eqref{ap:eq:E} gives
\[
 F(\pi)=\mathcal E_{\mathrm{rec}}
       -\frac{R(\pi)}{2Z^3}+\varepsilon(\pi).
\]
It remains to bound the remainder in~\eqref{ap:eq:remainder}.
Here $0\le s_j(\pi),z_j(\pi),t_j\le W$, $Z+z_j(\pi)\ge Z$,
$\sum_{j\in J}c_j=W$, and $\sum_{j\in J}c_j^2\le W^2$.
The two numerator terms therefore satisfy
\[
 \sum_{j\in J}\frac{c_js_j(\pi)z_j(\pi)^3}{Z^3(Z+z_j(\pi))}
 \le\frac{W^4}{Z^4}\sum_{j\in J}c_j=\frac{W^5}{Z^4},
 \qquad
 \sum_{j\in J}\frac{c_j^2t_jz_j(\pi)^2}{Z^3(Z+z_j(\pi))}
 \le\frac{W^3}{Z^4}\sum_{j\in J}c_j^2\le\frac{W^5}{Z^4}.
\]
The triangle inequality proves the stated bound on $|\varepsilon(\pi)|$ in~\eqref{ap:eq:expansion}.
\end{proof}

Lemma~\ref{ap:lem:identity} allows us to compare reciprocal values
through the quadratic cost. We place the decision threshold halfway between the two bounds
of Lemma~\ref{core:lem:gap}, after applying the scaling in
\eqref{ap:eq:expansion}. The remainder is smaller than the resulting
separation on either side.

\begin{theorem}[Hardness of the shifted reciprocal sum]\label{ap:thm:shift}
The \textnormal{\textsc{Shifted Reciprocal Sum}} decision problem is NP-complete.
\end{theorem}
\begin{proof}
Starting from a \textsc{Partition} instance, we construct the jobs of
Subsection~\ref{sec:core} and choose the offset~\eqref{ap:eq:Z},
the weights~\eqref{ap:eq:weights}, and the rational threshold
\begin{equation}\label{ap:eq:threshold}
 \theta=\mathcal E_{\mathrm{rec}}-\frac{K+L/2}{2Z^3}.
\end{equation}
For an order $\pi$ of these jobs, the completion times are
$C_j(\pi)=s_j(\pi)+c_j$. Using Lemma~\ref{ap:lem:identity}, we obtain
\[
 F(\pi)-\theta
 =\frac{K+L/2-R(\pi)}{2Z^3}+\varepsilon(\pi),
 \qquad |\varepsilon(\pi)|\le\frac{2W^5}{Z^4}.
\]
The term $K+L/2-R(\pi)$ is at least $L/2$ for a balanced order
and at most $-L/2$ for an unbalanced order. It remains to ensure that
$\varepsilon(\pi)$ cannot change the sign. Our choice of $Z$ gives
\[
 \frac{2W^5}{Z^4}<\frac{L}{8Z^3},
\]
since $Z>16W^5$ and $L\ge1$.
If the \textsc{Partition} instance is a yes-instance, there is a
balanced order $\pi$. Using $R(\pi)\le K$ from
Lemma~\ref{core:lem:gap} in the displayed identity, followed by the
remainder bound $2W^5/Z^4<L/(8Z^3)$, gives
\begin{align*}
 F(\pi)-\theta
 \ge\frac{L}{4Z^3}-\frac{2W^5}{Z^4}
 >\frac{L}{4Z^3}-\frac{L}{8Z^3}
   =\frac{L}{8Z^3}>0.
\end{align*}
If the \textsc{Partition} instance is a no-instance, every order
$\pi$ is unbalanced. Lemma~\ref{core:lem:gap} then gives
$R(\pi)\ge K+L$, and the same remainder bound yields
\begin{align*}
 \theta-F(\pi)
 \ge\frac{L}{4Z^3}-\frac{2W^5}{Z^4}
 >\frac{L}{4Z^3}-\frac{L}{8Z^3}
   =\frac{L}{8Z^3}>0.
\end{align*}
Consequently, the constructed instance admits an order with
$F(\pi)\ge\theta$ exactly when the \textsc{Partition} instance is
a yes-instance.
All processing times, targets, weights, $Z$, $\mathcal E_{\mathrm{rec}}$, and $\theta$ have polynomial
binary encoding length and are obtained by polynomially many rational
operations. This is a many-one reduction with a strict rational gap.
An order is a polynomial-size certificate. Its contributions are
rational numbers of polynomial encoding length, and summing them
exactly takes polynomial time. Thus, the problem belongs to NP.
\end{proof}

% ========================================================================
% Removing the offset
% ========================================================================
\subsection{Removing the Offset: Standard Airplane Refueling}\label{ap:sec:offset}
We now reduce \textsc{Shifted Reciprocal Sum} to
\textsc{Airplane Refueling}. We implement the offset $Z$ by adding a
job of length $Z$ that appears first in every optimal order. It then
delays each original job by exactly $Z$. We choose its weight so
that placing it later loses more than all original jobs can
contribute together.

Consider an arbitrary instance of \textsc{Shifted Reciprocal Sum},
with job set $J$, positive integer processing times $c_j$, positive
rational weights $b_j$, positive integer offset $Z$, and rational
threshold $\theta$. For this instance, write
$F(\pi)=\sum_{j\in J}b_j/(Z+C_j(\pi))$.
Let $q_j$ be the denominator of $b_j$ in lowest terms, and let $D$ be
the least common multiple of the $q_j$, $j\in J$. The common scaling
\begin{equation}\label{ap:eq:integerweights}
 v_j=Db_j\in\mathbb Z_{>0}\qquad (j\in J)
\end{equation}
makes all tank volumes integral and preserves the optimal orders.
Since all processing times are positive integers, every job completes
at time one or later. Thus, the original jobs contribute at most
$U=\sum_{j\in J}v_j$ to the objective~\eqref{ap:eq:arp} in any order.
Using this bound, we add an auxiliary job $*$ with processing time and
weight
\begin{equation}\label{ap:eq:dummy}
 c_*=Z,\qquad v_*=(U+1)Z(Z+1).
\end{equation}
The enlarged job set is $J^+=J\cup\{*\}$; the reciprocal objective
in~\eqref{ap:eq:arp} for this instance is summed over $J^+$.
All consumption rates and tank volumes are positive integers.
The following lemma shows that the auxiliary job implements the offset.

\begin{lemma}[The auxiliary job is first]\label{ap:lem:dummy}
Every optimal order for~\eqref{ap:eq:arp} places $*$ first.
Equivalently, every optimal aircraft dropout order drops it last.
\end{lemma}
\begin{proof}
If $*$ is not first, at least one unit of integer processing time
precedes it. Its contribution is at most $v_* /(Z+1)$.
Every other completion time is at least one, so all other contributions
sum to at most $U$. Consequently, the entire value is at most
\[
 \frac{v_*}{Z+1}+U=\frac{v_*}{Z}-1.
\]
Any order with $*$ first has value at least $v_*/Z$, which is
strictly larger. Thus, every optimal order places $*$ first.
\end{proof}

We obtain the main result by transforming the decision threshold
along with the objective.

\begin{theorem}[Airplane-refueling hardness]\label{ap:thm:arp}
\textnormal{\textsc{Airplane Refueling}} is NP-complete, even when
all tank volumes and consumption rates are positive integers.
Exact optimization is NP-hard.
\end{theorem}
\begin{proof}
We reduce from \textsc{Shifted Reciprocal Sum}, which is NP-complete
by Theorem~\ref{ap:thm:shift}. Given an arbitrary instance, we apply the
construction above and set
\[
 \Theta_{\rm ARP}=\frac{v_*}{Z}+D\theta.
\]
We show that this refueling instance is a yes-instance exactly when
the shifted instance is a yes-instance.

With $*$ first and the original jobs in order $\pi$, job $j\in J$
completes at $Z+C_j(\pi)=Z+s_j(\pi)+c_j$.
Since $v_j=Db_j$, the original jobs contribute
\[
 \sum_{j\in J}\frac{v_j}{Z+C_j(\pi)}
 =D\sum_{j\in J}\frac{b_j}{Z+C_j(\pi)}=DF(\pi).
\]
Every order $\pi$ of $J$ gives an order of $J^+$ by placing $*$
first. Conversely, by Lemma~\ref{ap:lem:dummy}, every optimal
order of $J^+$ has this form. Hence, the refueling optimum is
\[
 \mathcal A^*=\frac{v_*}{Z}+D\max_{\pi}F(\pi).
\]
Since $D>0$, our choice of threshold gives
\[
 \mathcal A^*\ge\Theta_{\rm ARP}
 \quad\Longleftrightarrow\quad
 \max_{\pi}F(\pi)\ge\theta.
\]
This proves the required equivalence for arbitrary source instances.

The construction adds one job. The common denominator satisfies
$D\le\prod_{j\in J}q_j$, so its binary encoding length is bounded
by the sum of the denominator encoding lengths. It can be computed
by successive greatest-common-divisor calculations. All tank
volumes, consumption rates, and the threshold $\Theta_{\rm ARP}$
then have polynomial encoding length and are obtained by
polynomially many integer and rational operations. Thus, this is a
polynomial-time many-one reduction to instances with positive
integer tank volumes and consumption rates.

An order is a polynomial-size certificate, and its rational value
in~\eqref{ap:eq:arp} can be evaluated and compared with the threshold
exactly in polynomial time. This proves membership in NP and hence
NP-completeness. Computing an optimal order is therefore NP-hard.
\end{proof}

% ========================================================================
% Hardness consequences
% ========================================================================
\section{Robust Appointment Scheduling and Block Stacking}\label{sec:applications}
The two applications use different stages of the reduction. In
robust appointment scheduling, the common underutilization rate
supplies the offset of the shifted instance, and lower cost
corresponds to a larger reciprocal sum. Block stacking uses the
unshifted airplane instance; a common scaling of the half-widths makes the
block data integral and scales every objective value by the same
positive factor. We specify the parameters and thresholds in each case.

\begin{corollary}[Robust appointment scheduling]\label{ap:cor:ras}
Consider robust appointment scheduling with interval uncertainty,
job-specific overage rates, and a common underutilization rate. Given a
rational threshold $\Theta$, it is NP-complete to decide whether some
appointment order $\rho$ has cost $\mathcal B(\rho)\le\Theta$. This
holds even when $u$, all $o_j$, and all interval endpoints
$\underline p_j,\overline p_j$ are positive integers.
\end{corollary}
\begin{proof}
We reduce from \textsc{Shifted Reciprocal Sum}. Given an arbitrary
instance, we clear the weight denominators as in
\eqref{ap:eq:integerweights}, obtaining $v_j=Db_j$, and set
\begin{equation}\label{ap:eq:robustmap}
 u=Z,\qquad o_j=c_j,\qquad \Delta_j=v_j.
\end{equation}
For job $j\in J$, we choose the processing-time interval $[1,1+v_j]$,
which has length $\Delta_j=v_j$. Given an order $\pi$ of $J$, we
consider the reversed appointment order
$\rho(j)=|J|+1-\pi^{-1}(j)$. Then
$O_j(\rho)=s_j(\pi)+c_j=C_j(\pi)$. We substitute $u=Z$ and
$\Delta_j=v_j$ into~\eqref{ap:eq:robustcost}. The identity
$ZC_j(\pi)/(Z+C_j(\pi))=Z-Z^2/(Z+C_j(\pi))$ separates the
constant contribution from the reciprocal sum. With
$U=\sum_{j\in J}v_j$, this gives
\begin{equation}\label{ap:eq:robustidentity}
 \mathcal B(\rho)=Z U-Z^2\sum_{j\in J}\frac{v_j}{Z+s_j(\pi)+c_j}
                 =ZU-DZ^2F(\pi).
\end{equation}
Reversal is a bijection between the two sets of orders. Thus, for
$\Theta_{\rm RAS}=ZU-DZ^2\theta$, we have
\[
 \min_{\rho}\mathcal B(\rho)\le\Theta_{\rm RAS}
 \quad\Longleftrightarrow\quad \max_{\pi}F(\pi)\ge\theta.
\]
All rates and interval endpoints are positive integers, and the
construction has polynomial encoding length by the denominator
bound in the proof of Theorem~\ref{ap:thm:arp}. This is a
polynomial-time reduction, so Theorem~\ref{ap:thm:shift} gives
NP-hardness. For a given order, the cost~\eqref{ap:eq:robustcost}
is a rational number that can be evaluated in polynomial time,
proving membership in NP.
\end{proof}

For block stacking, we reduce from airplane refueling with integer
data. A common scaling of the half-widths ensures that the resulting
blocks also have integer data.

\begin{corollary}[Block stacking without counterbalancing]\label{ap:cor:block}
Consider fully right-aligned stacks of blocks with arbitrary masses and
half-widths. Given a rational threshold $\Theta$, it is NP-complete to
decide whether some stacking order has overhang at least $\Theta$. This
holds even when all masses and half-widths are positive integers.
\end{corollary}
\begin{proof}
Consider an arbitrary \textsc{Airplane Refueling} instance with fleet
$J$, positive integer consumption rates $c_j$, positive integer tank
volumes $v_j$, and rational threshold $\theta$.
Let $H$ be the least common multiple of the denominators of
$v_j/c_j$, $j\in J$, in lowest terms. We give block $j$ mass
$\mu_j=c_j$ and half-width $\ell_j=Hv_j/c_j$.
Both quantities are positive integers. Since each denominator
divides $c_j$, we have $H\le\prod_{j\in J}c_j$; hence $H$ and all
block data have polynomial encoding length and can be computed in
polynomial time.

By~\eqref{ap:eq:block}, the fully right-aligned overhang in
top-to-bottom order $\pi$ is
\[
 \sum_{j\in J}\frac{\ell_j\mu_j}{\mathsf M_j(\pi)}
 =H\sum_{j\in J}\frac{v_j}{C_j(\pi)}=H\mathcal A(\pi).
\]
Thus, with the stacking threshold $\Theta=H\theta$, the stacking
instance is a yes-instance if and only if the refueling instance is
one. Theorem~\ref{ap:thm:arp} therefore gives NP-hardness even for
positive integer block data. An order is a
certificate whose overhang can be checked by exact rational
arithmetic in polynomial time, proving membership in NP.
\end{proof}

For the composed reductions from \textsc{Partition}, the scaling
factors have stronger bounds. For each original job $j\in J$ of the
shifted instance, substituting~\eqref{core:eq:targets}
into~\eqref{ap:eq:weights} gives
\[
 b_j=\frac{c_j}{2Z}\bigl[2Z^2+(2Z-W)c_j+c_j^2\bigr].
\]
Thus, every denominator $q_j$ divides $2Z$, and hence $D\mid 2Z$.
Moreover, $v_j/c_j$ is an integer multiple of $D/(2Z)$, so its
reduced denominator divides $2Z/D$. The auxiliary job has the integer
ratio $v_*/c_*=(U+1)(Z+1)$. It follows that $H\mid 2Z/D$ and
$DH\le2Z$. Since $Z=16W^5+1$, all integer data in the three
constructed instances are bounded by polynomials in $W$.

% ========================================================================
% Conclusions
% ========================================================================
\section{Conclusions}\label{sec:conclusion}
We showed that airplane refueling is NP-complete, which answers the
question posed by Woeginger~\cite{W2010}. Using the same quadratic
\textsc{Partition} gadget, we also established NP-completeness of
robust appointment scheduling with a common underutilization rate and
of block stacking without counterbalancing, even under the
positive-integer restrictions in Table~\ref{tab:scheduling-overview}.
The reciprocal embedding separates the yes- and no-instances by an
explicit rational gap, and the auxiliary job converts the shifted
objective into the original refueling objective. Together with the
application correspondences, this gives polynomial-time many-one
reductions and polynomially checkable order certificates for all three
models.

The composed reductions start from \textsc{Partition} and produce
integer data whose magnitudes are polynomially bounded in the sum of
the input integers. All numerical data, including the decision
thresholds, have polynomial binary encoding length. It remains open
whether airplane refueling is strongly NP-hard or admits a
pseudo-polynomial-time algorithm. A further direction is to adapt
the Taylor-coefficient construction to minimizing
$\sum_{j\in J}w_jC_j(\pi)^\beta$ for fixed $\beta>0$, $\beta\ne1$,
the power-cost family studied by Bansal et al.~\cite{BDTV2017}.

\Needspace{24\baselineskip}
\section*{AI Methodology}
The work used ChatGPT and Codex (OpenAI). AI-assisted checking
included rederiving the reciprocal identity and its remainder bound,
testing the rational thresholds and auxiliary-job construction with
exact arithmetic, and checking the objective transformations for
the applications. The author takes responsibility for the mathematical claims and their attribution.

The motivation to study this problem came from a previous project on
traffic flows by Graf, Harks, and Schedel~\cite{GHSflow}, which started
already in 2023.
In that problem, a similar (but not identical) combinatorial order problem appeared.
\section*{Acknowledgement}
I would like to thank Lukas Graf for helpful comments improving the exposition.
\begingroup\small
\bibliographystyle{plain}
\bibliography{airplane-refueling-np-hard}
\endgroup

\end{document}